\documentclass[12pt]{iopart}
\usepackage{graphicx}
\usepackage{caption}
\usepackage{xurl}

\usepackage{iopams}

\begin{document}

\title{Low-Cost Optical Detection of Emerald Green Pigment in 19th-Century Bookbindings}
    \author{Morgan Facchin$^1$, M. Pilar Gil$^2$, Erica Kotze$^2$, Edward Martin$^{2}$, William McCarthy$^3$, Jessica Burdge$^{2}$ and Graham~D.~Bruce$^1$} 
\address{$^1$SUPA School of Physics and Astronomy, University of St Andrews, North Haugh, KY16 9SS, UK}
\address{$^2$University Collections Division of the University of St Andrews Libraries and Museums, Library Annexe, North Haugh, St Andrews KY16 9SS, UK}
\address{$^3$School of Earth and Environmental Sciences, University of St Andrews, Bute Building,
Queen's Terrace, KY16 9TS, UK}
\ead{gdb2@st-andrews.ac.uk}
\vspace{10pt}
\begin{indented}
\item[]\today
\end{indented}
\markboth{}{}

\begin{abstract}

The presence of arsenical emerald green pigment, widely used in 19th-century bookcloth, presents ongoing conservation and safety challenges. Previous vis–NIR spectroscopic studies of historically validated bookbinding materials have demonstrated that emerald green exhibits distinctive and reliably identifiable reflectance spectra. However, such approaches rely on full spectral acquisition with specialist instrumentation, constraining accessibility in collection settings. Here, we show that relative reflectance measurements at a small number of wavelengths can reliably distinguish emerald green from other green pigments commonly found in 19th-century bindings. Using an extensive dataset of confirmed emerald-green and emerald-green-free books, we develop a simplified optical detection strategy based on reflectance ratios measured at three targeted wavelengths. Implemented in a handheld prototype, this method offers a practical solution for improving safety and accessibility in cultural heritage environments.
\end{abstract}

\section{Introduction}

Rare book collections constitute an essential component of cultural heritage, yet their preservation and safe access require careful consideration of the materials used in historic bindings. Research has shown that 19th-century bookcloths often contain pigments incorporating highly toxic heavy metals, including arsenic, lead, chromium, and mercury \cite{tedone2023toxic}. Examples include emerald green (copper acetoarsenite), Scheele’s green (copper arsenite), chrome yellow (lead chromate), and mercury-based pigments such as vermilion, all of which were prized for their vivid colours but pose significant health risks today \cite{fiedler1997artists}. Among these pigments, emerald green became particularly popular during the 19th century and is now recognised as both highly toxic and friable, creating potential exposure risks during handling \cite{tedone2022arsenic,vermeulen2023identification, gil2023detecting}. Recent assessments of hazardous materials in heritage collections have emphasised the risks posed by arsenical pigments, including emerald green, and the need for systematic identification strategies \cite{cecchi2025poison,baldwin2025addressing}.

The widespread use of emerald green in decorative arts and book production between approximately 1830 and 1900 means that thousands of volumes in library and museum collections may contain arsenic. Historical accounts and recent studies have documented its occurrence and highlighted the health implications for conservators and readers, including dermal transfer and airborne particulates \cite{tedone2023toxic, tedone2022arsenic, haslam2013deadly}. In response, many institutions have started the process of investigating their collections for these books \cite{cecchi2025poison, baldwin2025addressing, bell2025pages, hamilton2025assessing,goodall2025showing,boersma2025s,russick2025toxic}, while some have adopted precautionary measures such as restricting access to all green bindings from the period—a strategy that minimises risk but also unnecessarily limits access to non-toxic items \cite{gil2023detecting}. In addition to access restrictions, guidelines for safe handling and storage have been developed to minimise exposure risks, including recommendations for personal protective equipment and isolation protocols \cite{baldwin2025addressing, tedone2020arsenic, wetten2024arsenic, tedone2025handling}.

Accurate identification of emerald green in bookcloth is challenging because visual appearance alone is unreliable. Other pigments, including Scheele’s green and chrome green (a mixture of lead chromate and Prussian blue), were also widely used during the same period, and surface coatings, fading, and decorative embossing further complicate assessment \cite{herm2019emerald,desnica2003comparative}. Analytical techniques such as X-ray fluorescence (XRF), Raman spectroscopy, and Fourier-transform infrared spectroscopy have been employed to confirm pigment composition, while synchrotron-based X-ray absorption near-edge structure (XANES) has been used to characterise pigment degradation and mobility \cite{vermeulen2023identification, li2020degradation, pantoja2024hidden, russick2025multi}. However, these methods require costly instrumentation and specialist expertise, restricting their use to well-resourced institutions. Moreover, these techniques are not suitable for large-scale testing as they are slow, require expensive equipment, data analysis and specialised personnel \cite{bell2025pages, russick2025toxic}. A detection method suitable for large-scale testing should satisfy the following criteria: (1) high speed, (2) low cost, (3) non-destructiveness, and (4) automated data analysis.

Recent research has demonstrated that visible–near infrared (vis–NIR) spectroscopy can distinguish emerald green from other pigments through characteristic spectral features, offering a non-destructive and efficient alternative \cite{gil2023detecting}. Nevertheless, even portable spectrometers remain prohibitively expensive for many collections. There is therefore a clear need for a low-cost, accurate, and user-friendly method suitable for conservation settings. Here, by re-analysing an extensive vis–NIR reflectance dataset of validated 19th-century bookbindings \cite{gil2023detecting}, we identify three spectral regions whose reflectance values can be combined into two ratios that distinguish emerald green from other commonly encountered green binding materials. This allows the discriminatory information contained in the full spectra to be represented using a minimal set of measurements. The approach lends itself to a low-cost, handheld implementation using simple light-emitting diodes (LEDs) and photodiodes, with real-time analysis possible through straightforward electronics. By providing an accessible and accurate method for pigment identification, this work aims to support safer handling, informed decision-making, and improved access across diverse heritage contexts.

\section{Methods}

\subsection{Books}
A total of 667 nineteenth-century green bookbindings from the rare book collections of the University of St Andrews Libraries and Museums were used in this study. This corpus spans a broad range of historical binding materials and conditions, including books with differing cloth structures, surface coatings, decorative embossing, ageing characteristics, and degrees of discolouration. This diversity enables evaluation of reflectance behaviour across realistic variations in 19th-century bookcloth. These books were previously examined as part of a systematic heritage-science investigation into hazardous pigments in historical bindings \cite{gil2023detecting}. The presence of arsenic in the bookbinding was verified for a total of 79 books using a combination of Raman spectroscopy and scanning electron microscopy coupled with energy-dispersive X-ray spectroscopy (SEM-EDS). The presence of the copper acetoarsenite (emerald green) pigment was confirmed by Raman spectroscopy, thereby establishing a validated reference dataset for subsequent optical analysis. 
Throughout this manuscript, books confirmed to contain emerald green pigment are referred to as EG books, while books in which emerald green was not detected are referred to as EG-free books.

\subsection{Raman Spectroscopy}
Raman spectra were acquired using a Renishaw inVia Qontor confocal Raman microscope, equipped with a 17\,mW 633\,nm HeNe laser and an 1800\,lines/mm diffraction grating. Spectra were recorded over 100--1300\,cm$^{-1}$ at 1\,cm$^{-1}$ resolution, with measurements taken at a minimum of three locations per book to ensure reproducibility. Laser power was attenuated using filters to prevent thermal degradation, and acquisition parameters were optimised for signal-to-noise ratio. Cosmic ray removal and baseline correction were performed using Wire 5.5 software (Renishaw).

\subsection{SEM-EDS Analysis}
Elemental mapping was carried out using a JEOL JSM-IT200 system operating at 15\,kV under low vacuum (30\,Pa) with a backscattered electron detector (BED-C). Fragments measuring a few mm$^{2}$ were mounted on carbon tape without coating to preserve surface integrity.

\subsection{Vis–NIR Reflectance Spectroscopy}
Reflectance spectra were acquired using an ASD TerraSpec Halo handheld spectrometer covering 350–2500\,nm. Measurements were taken with the contact probe pressed against the bookcloth to exclude ambient light. Calibration was performed against a Spectralon reference before each session. At least two replicate measurements were recorded per book to ensure reproducibility.

\section{Results and Discussion}

\subsection{Colour analysis} 
A seemingly straightforward strategy to detect the presence of emerald green pigment might be to perform colour analysis based on images of book covers. This is an appealing approach as it only requires inexpensive equipment and simple analysis. In this section, we show that colour analysis using an ordinary camera under ordinary illumination is not sufficient to identify emerald green books. 

\begin{figure}[tb!] 
\centering\includegraphics[width=0.95\textwidth]{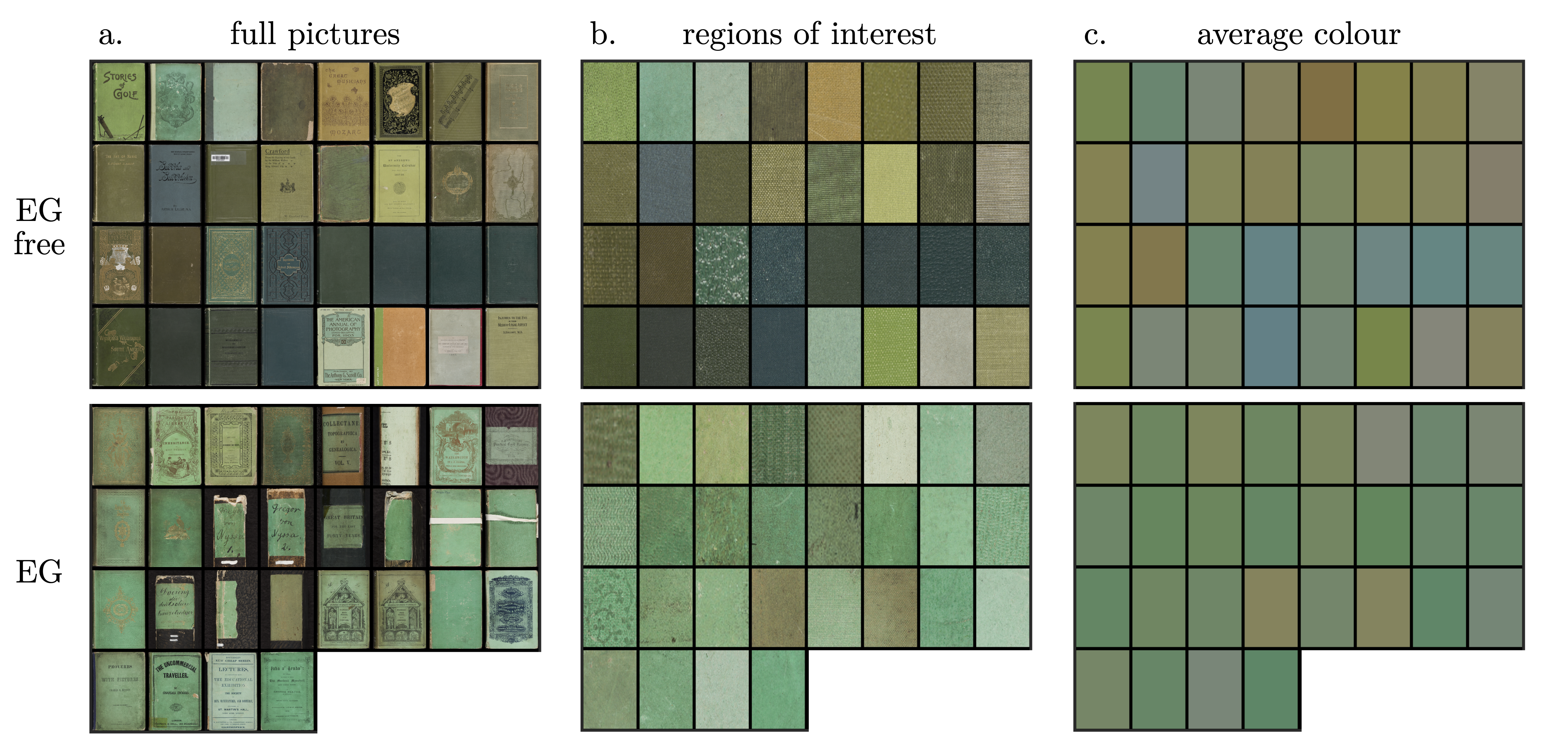}
\captionsetup{font=footnotesize,width=0.8\textwidth}
\caption{
\textbf{a.} Set of books used for colour analysis, 32 EG-free books and 28 EG books. \textbf{b.} Small regions of uniform colour used for the analysis. \textbf{c.} Average colour within each region with normalised brightness.}
\label{tiles}
\end{figure}

We use images of 28 EG books and 32 EG-free books, all taken under identical diffuse white-light illumination (Fujifilm GFX100s camera, 120mm macro lens, Elinchrom ELC500 lights). Images were captured with calibrated colour accuracy (FADGI 4\*, $\Delta E_{2000} < 3$) using a ColorChecker SG profile. 
To perform colour analysis, we select a region of uniform colour, free from text or decoration, within each picture. For each region, we determine the average colour by computing the average value of the RGB channels (Red, Green, Blue) of all pixels within that region. In order to characterise the intrinsic colour independently of brightness, we convert each image from the RGB to the HSV (Hue, Saturation, Value) representation, in which colour (contained in H and S) is decoupled from brightness (contained in V).  
Fig. \ref{tiles} shows the pictures of each book (a), their corresponding selected region (b), and the average colour (c) with a normalised brightness set to the average brightness across all 60 books (V $=0.53$). 

\begin{figure}[tb!] 
\centering\includegraphics[width=0.8\textwidth]{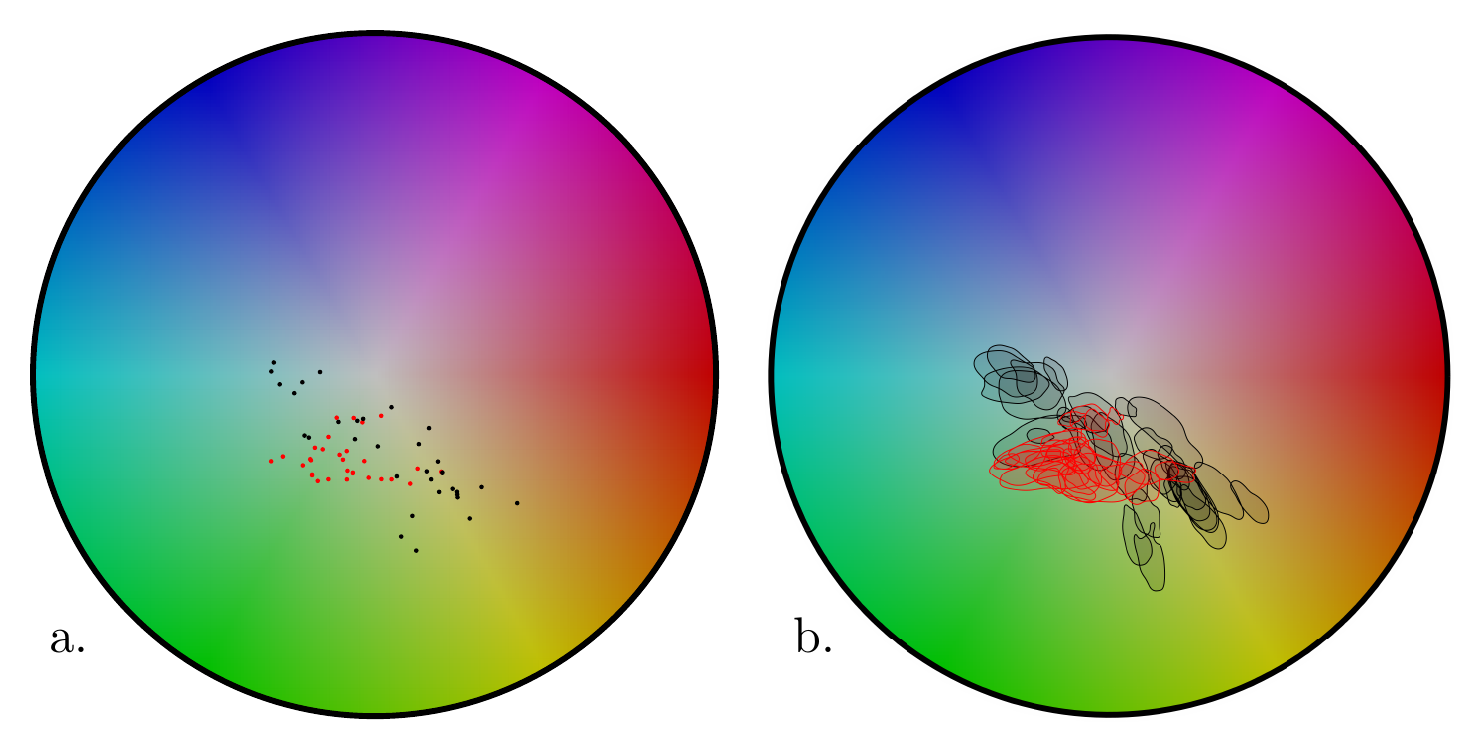}
\captionsetup{font=footnotesize,width=0.8\textwidth}
\caption{\textbf{a.} Average colour of 28 EG books (red) and 32 EG-free books (black) plotted in HS colour space, computed from the regions of interest in Fig. \ref{tiles}b.
\textbf{b.} Colour variability of each book, represented by the iso-density contour containing 70\% of the probability density.
The significant overlap between the two groups leads to a 47\% probability of false-positive identification of an EG book. Therefore, a purely colour-based method cannot efficiently identify EG books.}
\label{fig:colour}
\end{figure}

The resulting average HS coordinates of each book are shown in Fig. \ref{fig:colour}a. As H is a cyclic variable, the HS values can be plotted in polar coordinates, where H is the polar angle between 0 and $2\pi$, and S the radial coordinate from 0 to 1. Each book is represented by one point in this colour space. 

To capture the colour variability of each book around its average, we randomly sample 200 pixels from each region of interest and extract their HS values. Each resulting cluster is used to estimate the underlying probability distribution of HS values for each book via Kernel Density Estimation (KDE), with the bandwidth of the Gaussian kernel set according to Silverman’s rule. We then display the dispersion of colours as the iso-density contour enclosing 70\% of the probability distribution in Fig. \ref{fig:colour}b. 

To quantify the degree of overlap between the two clusters in HS space, we compute the fraction of EG-free books that would be considered positive using a colour-based criterion. In order to define such a criterion, we apply the same KDE method to the set of 28 EG books in Fig. \ref{fig:colour}a and extract the contour including 99\% of the probability distribution. 47\% of the EG-free books fall within that region, from which we infer that this detection criterion would yield about 47\% of false positives.

\subsection{Reflectance spectra}
\begin{figure}[t!] 
\centering\includegraphics[width=0.95\textwidth]{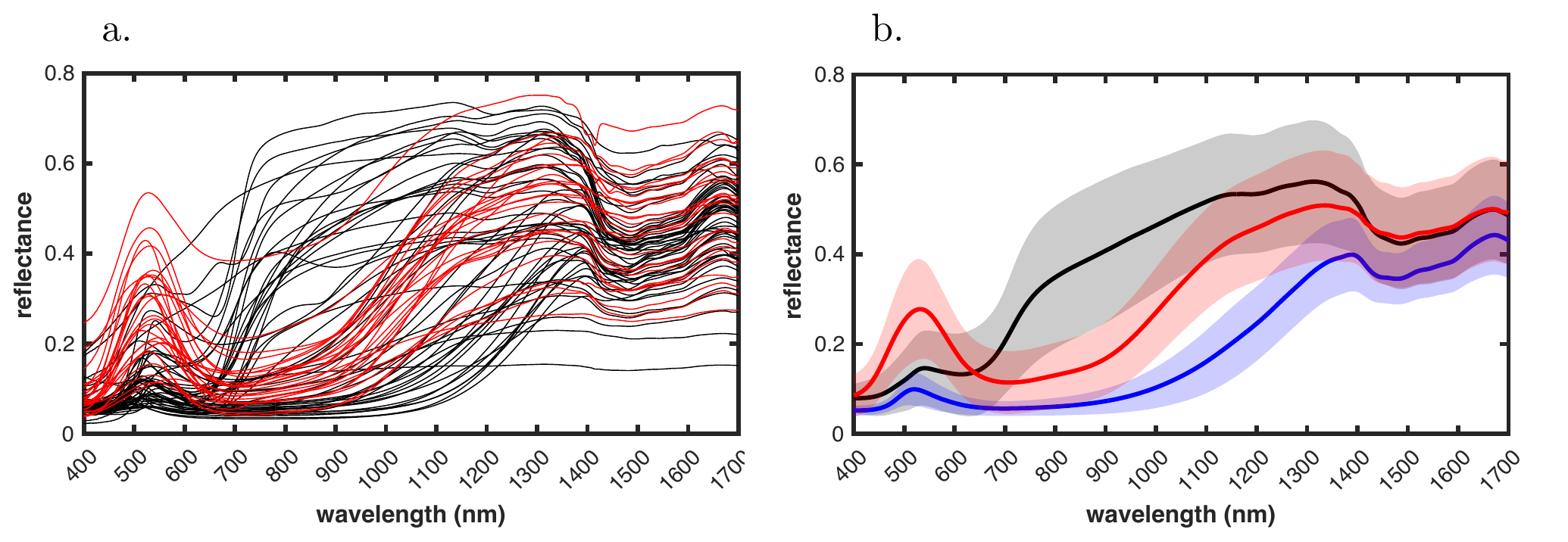}
\captionsetup{font=footnotesize,width=0.8\textwidth}
\caption{\textbf{a.} Reflectance spectra of our testing set of EG books (red) and EG-free books (black), measured with a commercial spectrometer. \textbf{b.} Average reflectance spectrum of EG books (red) and two distinct subgroups of EG-free books (black and blue), and their standard deviation (shaded region). }
\label{fig:spectra}
\end{figure}

As colour analysis is not sufficient, we examine instead the full spectrum of the reflected light. To this end, we use the validated reflectance spectra of 19th-century green books measured in Ref.~\cite{gil2023detecting} using a portable spectrometer (ASD TerraSpec Halo). From these books, we analyse a representative sample of 25 EG books and 51 EG-free books. 
The reflectance spectrum is defined as the fraction of light reflected by the book cover as a function of wavelength, compared to a Spectralon sample. Figure \ref{fig:spectra}a shows the reflectance spectrum of each book in the test set, where the spectra of EG books are shown in red and the EG-free books are shown in black.

Between 700\,nm and 1400\,nm, two distinct groups of EG-free spectra can be visually identified, one lying below and the other above the average EG spectrum. In order to identify statistical differences between these different groups, we compute their average spectrum, and show a measure of dispersion around this average as a shaded region of width equal to the standard deviation of the reflectance values at each given wavelength. The resulting profiles are shown in Fig. \ref{fig:spectra}b. The blue group is defined as the spectra that are below the average reflectance of the EG books at 850\,nm (which is 0.13). 

From this plot, we can observe that the spectra in the black group are on average higher around 850\,nm and lower around 525\,nm than the EG books. This makes them distinguishable by taking the ratio between the reflectance at those two wavelengths. Using ratios of reflectance values, rather than absolute intensity, provides robustness to variations in illumination, surface condition, and sensor response, allowing the classification to remain stable across diverse historical materials. We denote this ratio as $R_1$, defined as $R_1= \rho_{850}  /  \rho_{525}  ,$  with $\rho$ the reflectance. This ratio gives lower values for the EG group and higher values for the black group. 

As shown in Figure \ref{fig:spectra}b, the blue-group spectra lie below those of the EG group at both 525\,nm and 850\,nm. Thus, $R_1$ is insufficient for differentiating those groups. We therefore consider an additional wavelength region where their reflectance values are comparable, around 1550\,nm, and define the second ratio  $R_2= \rho_{1550}  /  \rho_{525}  ,$ which gives lower values for the EG group and higher values for the blue group.

\begin{figure}[t!] 
\centering\includegraphics[width=0.95\textwidth]{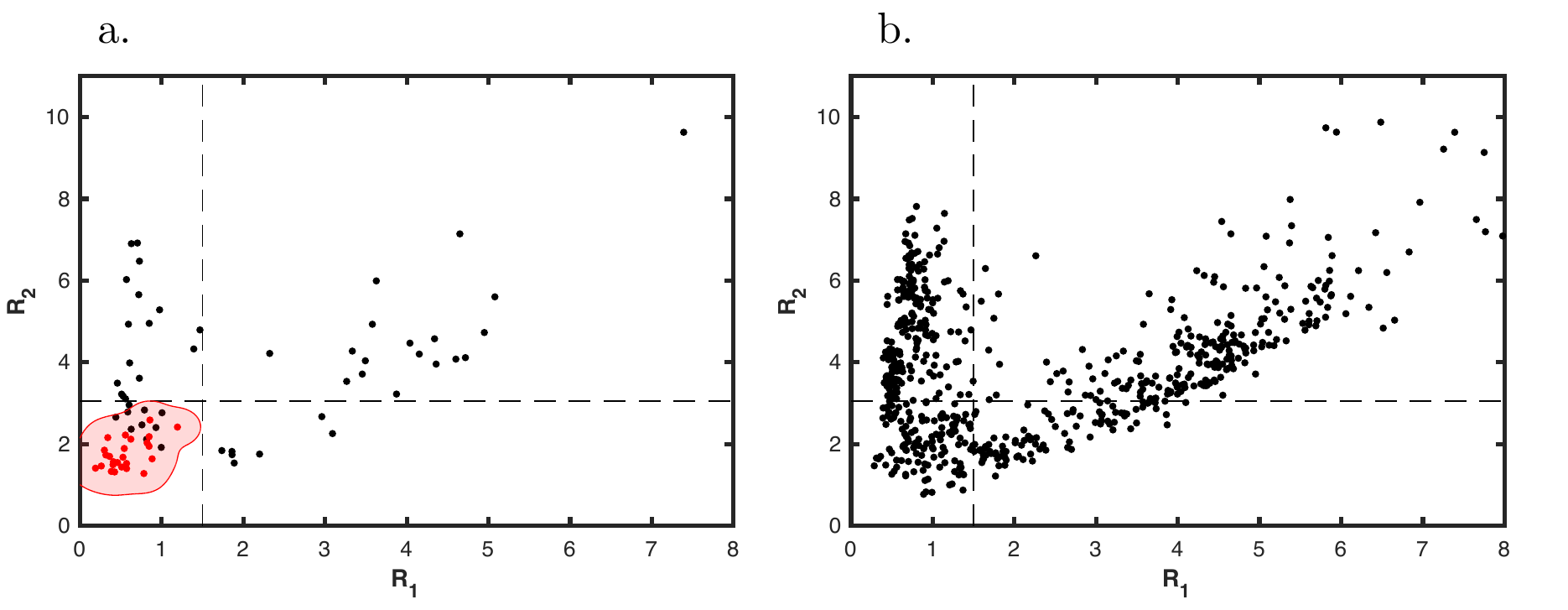}
\captionsetup{font=footnotesize,width=0.8\textwidth}
\caption{\textbf{a.} Reflectance ratios $R_1=\rho_{850}/\rho_{525}$ and $R_2=\rho_{1550}/\rho_{525}$ for our set of EG books (red) and EG-free books (black). A clear clustering is found, which allows a simple detection criterion using two threshold values indicated by the dashed lines. \textbf{b.} $R_1-R_2$ plot using a diverse set of 667 books. }
\label{fig:R1R2}
\end{figure}

Fig. \ref{fig:R1R2}\,a shows the values of $R_1$ and $R_2$, calculated for each book shown in Fig. \ref{fig:spectra}\,a. In this graph, each dot represents one book, at a horizontal and vertical position corresponding to its $R_1$ and $R_2$ ratio, respectively. We find a clear clustering of the EG books, from which a simple detection criterion can be extracted by defining a threshold value along each of the two dimensions. This clustering demonstrates that the information required to identify emerald green can be captured in a minimal representation, enabling reliable classification using only three reflectance values rather than full spectral acquisition. We determine these two threshold values by estimating the underlying probability distribution of the EG books in this $R_1-R_2$ plot using a KDE method, similar to what we used in Fig. \ref{fig:colour}\,b. Using a contour of iso-density that contains 99\% of the probability distribution, we find threshold values of $R_1=1.5$ and $R_2=3.05$, shown as dashed lines in Fig. \ref{fig:R1R2}\,a. 

This detection criterion, by design, contains all the EG books and therefore yields 100\% true positives; accordingly, no false negatives are observed in the tested dataset. A few negative books are found in the lower-left quadrant, yielding 20\% false positives (and 80\% true negatives). This corresponds to 100\% sensitivity and 80\% specificity. These figures are summarised in Table \ref{perf}.

    \begin{table}[ht!]
\centering
\caption{Confusion Matrix of EG detection using two threshold values for $R_1$ and $R_2$, based on the reflectance spectra shown in Fig. \ref{fig:spectra}b.}
\begin{tabular}{|c|c|c|}
\hline
  & \textbf{Predicted EG} & \textbf{Predicted EG-free} \\
\hline
\textbf{Actual EG}     & 100\% (True Positives) & 0\% (False Negatives)  \\
\textbf{Actual EG-free} & 20\% (False Positives)  & 80\% (True Negatives)  \\
\hline
\end{tabular}
\label{perf}
\end{table}

For comparison, Fig. \ref{fig:R1R2}b shows the same $R_1$ and $R_2$ ratios calculated from the reflectance spectra of the wider set of 667 books measured in \cite{gil2023detecting}. This large and diverse collection provides an empirical reference distribution for 19th-century green books in the $R_1-R_2$ plane. We observe that 19\% of these books fall in the lower-left quadrant. This suggests that 19\% of the global population of 19th-century green books would be suspected of containing emerald green using our detection method, which is consistent with studies performed in other collections using XRF \cite{tedone2022arsenic,bell2025pages,russick2025toxic,higareda2023poisonbook}.

To give a sense of the implications in large-scale testing, if a representative set of 100 books is quarantined based on colour and period, comprising 20 EG and 80 EG-free books, our method would identify all 20 EG books, and correctly exclude 80\% of the EG-free books (80\% of 80, that is, 64). This would reduce the number of quarantined books from 100 to 36, on which further testing with Raman spectroscopy may be performed to identify the EG books.

Note that the books used to define our detection criterion (Figs. \ref{fig:spectra} and \ref{fig:R1R2}a) have been deliberately selected to be statistically representative of the wider 667-book corpus across the four quadrants of the $R_1-R_2$ plane, thereby ensuring that the criterion was not derived from an unrepresentative subset. Most of the remaining books in the wider corpus had not, however, been independently tested using Raman spectroscopy or XRF.

\subsection{A prototype for optical EG detection}

Our findings indicate that accurate detection of emerald green pigment does not require a complete reflectance spectrum; three targeted wavelengths are sufficient. This insight supports the design of a simplified, cost-effective instrument focused on these key wavelengths, rather than relying on expensive conventional spectrometers.

\begin{figure}[t!] 
\centering\includegraphics[width=0.95\textwidth]{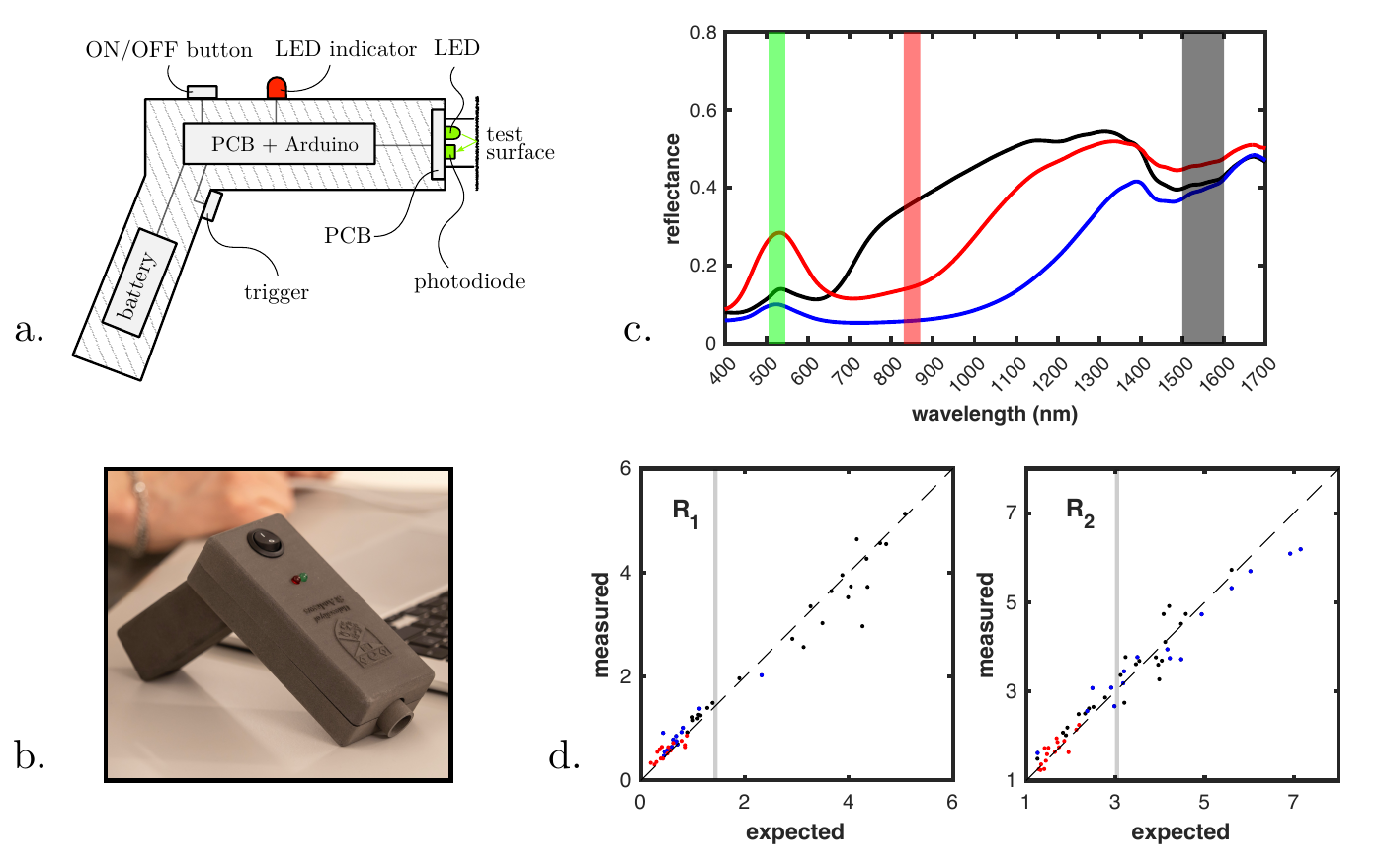}
\captionsetup{font=footnotesize,width=0.8\textwidth}
\caption{Prototype emerald green detector. \textbf{a.} Sketch and \textbf{b.} Photo of the prototype's design.  \textbf{c.} Spectral bands measured by the prototype shown on top of the average spectra of Fig. \ref{fig:spectra}b. \textbf{d.} Expected versus measured reflectance ratios for a set of testing books (the threshold values of Fig. \ref{fig:R1R2} are shown as vertical lines). 
}
\label{proto}
\end{figure}

We developed a prototype of such an instrument, shown in Fig. \ref{proto}. It consists of three LEDs, each emitting light with a spectrum centred on one of the three key wavelengths of 525\,nm, 850\,nm, and 1550\,nm (respectively: Optek OVLBG4C7, Broadcom HR5P-N1FA-00000, and Marktech Optoelectronics MTE5115C2), with an FWHM (full width at half maximum) of 40\,nm, 40\,nm, and 100\,nm, respectively (as indicated in Fig.~\ref{proto}c). The amount of reflected light is measured using two photodiodes, one sensitive to the 525\,nm and 850\,nm light (Osram BPW 34), and one to the 1550\,nm light (Marktech Optoelectronics MTPD3001D3-030). The reflectance for a given wavelength is computed from the voltage of its corresponding photodiode as  

\begin{equation}\label{reflec}
    \rho=\frac{v-v_0}{v_1-v_0}, 
\end{equation}
where $v$ is the voltage measured for a test surface, $v_0$ is the voltage measured when no surface is presented to the instrument, and $v_1$ is the voltage measured with a reference surface. We use Spectralon as a reference surface, which has a known reflectance of 0.98 at those three wavelengths. 

The three LEDs and the two photodiodes are all mounted on a single PCB and contained in a cylindrical probe that is placed against the test surface. To isolate the response at each wavelength, the LEDs are switched on sequentially for 15 ms each, during which the corresponding photodiode readings are acquired. The total measurement time is approximately $50$ ms. 
The device is powered by a 9V battery (6LR61), and driven by an Arduino preloaded with the values $v_0$ and $v_1$ (which are device-specific) as determined in a calibration phase. It then computes the reflectance at each wavelength via Eq. (\ref{reflec}), evaluates the two ratios $R_1$ and $R_2$, and checks them against the criterion shown in Fig. \ref{fig:R1R2}. The result is given to the user through both an audible beep and coloured LED indicators.  
 
To quantify the effect of reducing continuous spectral acquisition to three optical channels, we compared the prototype measurements with the same reflectance ratios calculated by averaging the TerraSpec spectra over the corresponding LED bands (Fig.~\ref{proto}d). The prototype closely reproduced the full-spectrum-derived ratios, with 96\% and 92\% of the variance explained for $R_1$ and $R_2$, respectively. The resulting false-positive rates differed by less than two percentage points, while the false-negative rates were both 0\%. Thus, although the prototype does not retain a continuous spectrum, it reproduces the ratio-based classification with minimal loss of performance.

The practical utility of the approach is demonstrated through deployment at 10 collecting institutions across Scotland, where the presence of emerald green was identified in 154 books from approximately 11,000 candidates, illustrating its suitability for large-scale collection screening.

\section{Conclusions and Outlook}

This study demonstrates that simplified optical measurements that strategically sample the full vis-NIR reflectance spectrum can provide rapid and non-destructive screening for emerald green pigment in 19th-century bookbindings. By reducing the measurement system to three targeted wavelengths, we show that practical low-cost instrumentation can be developed for large-scale heritage applications. The approach is intended as a screening method for large collections, complementing rather than replacing full-spectrum or confirmatory analyses where more detailed characterisation is required. The strong discriminatory performance of this simplified approach is grounded in an extensive dataset of emerald green and emerald-green-free bindings validated using Raman spectroscopy and SEM-EDS, providing confidence in its reliability across diverse historical materials.
These results highlight the value of combining heritage-science datasets, analytical validation, and optical engineering approaches within interdisciplinary conservation research.

While the method shows strong discriminatory performance, its effectiveness depends on the representativeness of the datasets used to define classification thresholds. Further validation across larger and more diverse collections will support continued refinement, particularly for uncommon binding structures, degraded or coated surfaces, and mixed pigment systems.

Future work will focus on extending this approach to additional hazardous pigments and exploring refinements such as additional wavelength channels or multivariate analysis to improve performance in borderline cases. These developments will further support scalable risk assessment and safer access to cultural heritage materials.

\section*{Data availability} The data underpinning this work will be available through the University of St Andrews Research Data Portal.

\section*{Acknowledgement}
This work was supported by funding from the University of St Andrews Impact and Innovation Fund, and the EPSRC Place Based Impact Acceleration Account programme under grant EP/Y024109/1.

\section*{References}
\bibliography{sample}

\end{document}